\documentclass[10pt,conference,authorversion]{IEEEtran}
\usepackage{cite}
\usepackage{amsmath,amssymb,amsfonts}
\usepackage{graphicx}
\usepackage{textcomp}
\usepackage{xcolor}
\usepackage{booktabs}
\usepackage{url}
\usepackage{tikz}
\usepackage{cite}
\AtBeginDocument{}
\usepackage{pgfplots}
\pgfplotsset{compat=1.16}
\providecommand{\circled}[1]{\raisebox{.4pt}{\textcircled{\raisebox{-.6pt}{\tiny #1}}}}
\definecolor{exspec}{HTML}{EEF3F8}
\definecolor{extest}{HTML}{F3F3F3}
\definecolor{exdel}{HTML}{C8501E}
\definecolor{exadd}{HTML}{1F5F8B}
\newif\iffinal
\finalfalse
\iffinal
  \newcommand{\todo}[1]{}
\else
  \newcommand{\todo}[1]{{\color{red}\textbf{[TODO: #1]}}}
\fi
\usepackage{enumitem}
\usepackage[hidelinks]{hyperref}

\newif\ifanon

\begin{document}

\title{Spec Decay in OpenSpec: An Empirical Study of Spec–Code Contradictions}

\ifanon
\author{\IEEEauthorblockN{Anonymous Author(s)}
\IEEEauthorblockA{\textit{Anonymous Institution}}}
\else
\author{\IEEEauthorblockN{Samra Mehboob}
\IEEEauthorblockA{\textit{Ruhr University Bochum}\\
Bochum, Germany\\
samra.mehboob@acm.org}
\and
\IEEEauthorblockN{Yannic Noller}
\IEEEauthorblockA{\textit{Ruhr University Bochum}\\
Bochum, Germany\\
yannic.noller@acm.org}}
\fi

\maketitle

\begin{abstract}
In spec-driven development (SDD), coding agents implement software from a specification of its intended behavior.
In a recent study of SDD, practitioners report \emph{spec decay}: the code changes, but the specification does not.
To our knowledge, no prior work has measured how often later changes contradict the specification.
We study 257 OpenSpec repositories in Python, Java and TypeScript from the SpecMine dataset.
A jury of three large language models links specification scenarios to the tests written in the same OpenSpec change, and we follow the resulting scenario--test pairs through the commit history.
When a test is later edited, the jury judges whether the edit contradicts the scenario.
To detect scenario--code contradictions, we run the original test of each pair on later versions of the code, and the jury judges whether a failure contradicts the scenario.
In Python and TypeScript, the jury reports scenario--test contradictions in 10.1\% of 2,258 pairs with a later test edit and scenario--code contradictions in 7.7\% of 981 checked scenarios; in Java, it reports no scenario--test contradictions.
Based on a manual check of 143 reported contradictions, we estimate that 61\% of the scenario--test and 53\% of the scenario--code contradictions are real.
Of the pairs with a scenario--test contradiction, 69.8\% still had an unchanged scenario at our data cutoff.
Our results suggest that SDD tools should link scenarios to their tests and prompt developers to update a scenario in the same commit that contradicts it.
\end{abstract}


\section{Introduction}
\label{sec:intro}
Spec-driven development (SDD) is an emerging practice in agentic software engineering in which a structured specification of the intended behavior, drafted by the coding agent and curated by the developer, guides the agent's implementation.
Unlike a chat prompt, the specification is kept in the repository, so teammates and later agents can consult it.
Tools such as OpenSpec, Spec Kit and Kiro guide the agent from a developer's request to a specification, a plan and a list of tasks before it writes code.
These tools differ in how they record a modification~\cite{specmine}: Spec Kit writes a specification for each requested feature and leaves it to the team to update later, Kiro edits the existing specification of the feature, and OpenSpec writes each modification separately.
In OpenSpec, the main specification has one \texttt{spec.md} file per feature, such as authentication; this file is also called the source of truth for the current behavior of the system.
Each modification is planned as an OpenSpec \emph{change}: a folder with a proposal, a list of tasks and the requirements to be added, modified or removed.
When the OpenSpec change is implemented, the developer archives it with an OpenSpec command that first merges the requirements into the main specification and then moves the folder to an archive~\cite{openspec}.
If an agent or a developer later alters the behavior that the code implements or that the tests check, without updating the main specification file, the specification becomes outdated. This is called \emph{spec decay}~\cite{specmine}.
\begin{figure}[tb]
\centering
\setlength{\fboxsep}{3pt}
\colorbox{exspec}{\parbox{\dimexpr\columnwidth-2\fboxsep\relax}{\footnotesize
\textbf{(a) Specification scenario}\\[2pt]
\textsc{when} user runs \texttt{auq history -{}-json} \hfill\circled{1}\\
\textsc{then} output \textsc{shall} be a valid JSON array \hfill\circled{2}
}}\\[3pt]
\colorbox{extest}{\parbox{\dimexpr\columnwidth-2\fboxsep\relax}{\footnotesize
\textbf{(b) Test that checks the scenario}\\[2pt]
{\scriptsize\ttfamily await runHistoryCommand(["-{}-json"]); \hfill{\normalfont\circled{1}}\\
const parsed = JSON.parse(output);\\
expect(Array.isArray(parsed)).toBe(true); \hfill{\normalfont\circled{2}}}}}\\[3pt]
\colorbox{extest}{\parbox{\dimexpr\columnwidth-2\fboxsep\relax}{\footnotesize
\textbf{(c) Test edit that introduces the contradiction}\\[2pt]
{\scriptsize\ttfamily commit: "[...] JSON output wraps items in\\
\{ items, pagination \} object."\\[2pt]
\textcolor{exdel}{- expect(Array.isArray(parsed)).toBe(true);}\\
\textcolor{exadd}{+ expect(Array.isArray(parsed.items)).toBe(true);} \hfill{\normalfont\circled{2}}\\
\textcolor{exadd}{+ expect(parsed).toHaveProperty("pagination");}}}}
\caption{Example of a test edit that contradicts the specification, from
\href{https://github.com/paulp-o/ask-user-questions-mcp/blob/7d41b1b/openspec/specs/cli-interface/spec.md?plain=1\#L570-L574}{specification (\texttt{7d41b1b})} and
\href{https://github.com/paulp-o/ask-user-questions-mcp/commit/be82ad8}{test edit (\texttt{be82ad8})}.}
\label{fig:example}
\end{figure}
Figure~\ref{fig:example} shows an example from our data, taken from a TypeScript repository.
The tool \texttt{auq} has a \texttt{history} command that lists past sessions, and the option \texttt{-{}-json} prints this list as JSON.
One OpenSpec change specified that running the command with this option~\circled{1} prints a JSON array~\circled{2} (Fig.~\ref{fig:example}a).
Our approach links this scenario to a test that was added in the same change, which runs the command and checks for this array (Fig.~\ref{fig:example}b).
A later commit added pagination, which changed the output from an array to an object that contains the array.
The commit also edited the test to expect this object (Fig.~\ref{fig:example}c).
The output is still valid JSON, but it is no longer an array, as the specification requires.
The main specification was not updated, and at our data cutoff it still requires an array.

Inconsistencies between documentation and source code have been studied extensively~\cite{zhi2015documentation,rani2023comment}, including outdated references to code elements in documentation~\cite{tan2024outdated} and inconsistencies between code comments and the code they describe~\cite{wen2019codecomment,panthaplackel2021jit}.
Unlike these artifacts, which describe code after it is written, the specification in SDD comes before the code: the coding agent implements the code from it.
Yet, to our knowledge, no earlier work has measured how often SDD specifications decay, and whether they are then corrected.

In this paper, we study spec decay in OpenSpec repositories.
To detect it, we use the tests written in the same OpenSpec change as a requirement, such as the test in Fig.~\ref{fig:example}b, because these tests check the specified behavior.
We follow these tests through later commits.
A later commit \emph{contradicts} the specification if it edits such a test so that the test asserts a behavior other than the specified one (Fig.~\ref{fig:example}c), or if it modifies the code that the test runs so that the code no longer does what the specification states.
We count such a commit only if it leaves the specification unchanged.
A jury of three LLMs judges by majority vote whether each of these commits contradicts the specification.
We analyze 257 OpenSpec repositories in Python, Java and TypeScript from SpecMine~\cite{specmine}, and ask three research questions:

\begin{enumerate}[label=\textbf{RQ\arabic*}, leftmargin=*, align=left, labelsep=0.5em, itemsep=2pt]
  \item {How often do later edits of a test contradict the specification that the test was written with?}
 \item {How often do later edits of the code under test contradict the specification that the test was written with?}
  \item {Is a contradicted specification updated later, how soon, and does the update resolve the contradiction?}
\end{enumerate}
\noindent\textbf{Main findings.} 
We find that when a linked test is later edited, the edit contradicts the scenario in 10\% of the scenario--test pairs, affecting half of the Python and TypeScript repositories with such edits and none of the Java repositories (RQ1).
At our data cutoff, the code contradicts 7.7\% of the scenarios that are still in the main specification and whose linked test we could run (RQ2).
Most contradicted scenarios stay unchanged: four months after the contradiction, 75\% of them in Python and 68\% in TypeScript have not changed (RQ3). 
Of the 64 updates, only 31.3\% resolve the contradiction by rewriting the scenario to match the test, while 56.3\% delete the scenario.
In a manual check of the contradictions that the jury reports, we confirm 60 of 98 (61\%) for RQ1 and 25 of 45 (53\%, weighted by language) for RQ2.

\noindent\textbf{Contributions.}
We contribute (1) an empirical study of spec decay in 257 OpenSpec repositories, which measures how often later test edits and code changes contradict the scenarios they were written with and whether the contradictions are resolved (Section~\ref{sec:results}), and (2) a dataset of 2,461 tests linked to the requirement scenarios they check, with all verdicts, prompts and scripts, for future studies of how specifications and code evolve together.
\section{Related Work}

\textbf{Spec-driven development.}
Empirical work on SDD has studied how developers use it and whether it improves code.
The SpecMine dataset~\cite{specmine} contains 470,795 specification files from 73,030 repositories and comes with interviews with practitioners about how they work with SDD tools. Hill~\cite{sddesem2026} finds in 119 repositories that specification artifacts are not associated with fewer defects, but does not study whether the specifications stay consistent with the code.
We address this gap using SpecMine.

\textbf{Outdated documentation.}
Existing work on outdated documentation detects names that no longer exist in the code.
Tan et al.~\cite{tan2024outdated} find references to deleted code elements in the documentation of most of over 3,000 GitHub projects, and Treude and Baltes~\cite{treude2026contextrot} find such references in the AI context files of 23.0\% of 356 repositories.
Comments, too, change only in part with the code they describe~\cite{fluri2007,wen2019codecomment}, and inconsistent comment updates are associated with bugs~\cite{ibrahim2012}.
By comparing each scenario with the test written together with it, we detect not only stale names but also changed behavior.

\textbf{Documentation and behavior.} CASCADE~\cite{cascade} and METAMON~\cite{lee2025metamon} check documentation against the behavior of the code by generating tests, and judge consistency at a single point in time.
We do not generate tests: we use the tests that developers wrote in the same change as each scenario, since tests co-evolve with the code they check~\cite{zaidman2011coevolution}, and follow them and the code they execute through later commits.

\section{Study Design}
\label{sec:design}

In OpenSpec, each requirement is a sentence with \textsc{shall} or \textsc{must}, illustrated by \emph{scenarios} that describe a situation (\textsc{when}) and its expected outcomes (\textsc{then}, \textsc{and}), much like a user story with its acceptance criteria; Fig.~\ref{fig:example} shows one scenario.
We study single scenarios rather than whole specification files because a scenario has the structure of a test case, so each of its expected outcomes can be checked by an assertion.
For each scenario, we take the tests added or edited in the same change and follow them after the change is archived ($t_0$ in Fig.~\ref{fig:pipeline}, A--C).
For RQ1, we compare each later edit of a test with its scenario; for RQ2, we run the original test on later code and compare each failure with the scenario; for RQ3, we follow the scenario's text after a contradiction (D, E).

\definecolor{pdblue}{HTML}{1F5F8B}
\definecolor{pdfill}{HTML}{EEF3F8}
\definecolor{pdgrey}{HTML}{7F8C99}
\definecolor{pdlight}{HTML}{D5DBE1}
\definecolor{pdlblue}{HTML}{8FB4D4}
\definecolor{pdorange}{HTML}{C8501E}
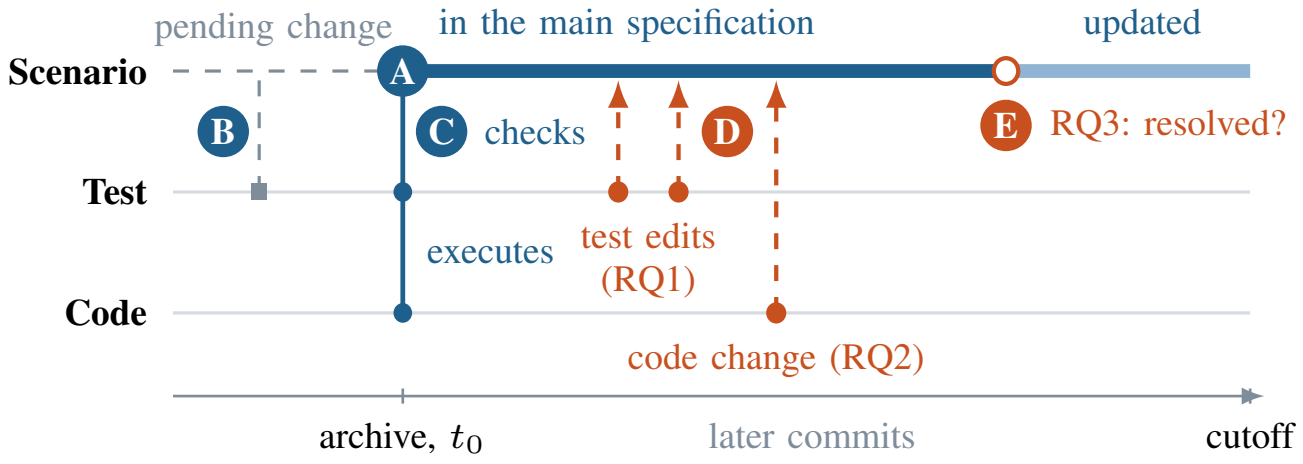
\begin{figure}[t]
\centering
\begin{tikzpicture}[font=\scriptsize, x=0.95cm, y=1cm,
  badge/.style={circle, fill=pdblue, text=white, font=\scriptsize\bfseries, inner sep=0pt, minimum size=3.4mm},
  cnt/.style={draw=pdblue, fill=pdfill, line width=0.5pt, rounded corners=1.5pt, align=center, inner sep=2pt, text width=1.22cm}]
  \def\L{0.95}\def\Xb{1.55}\def\Xo{2.55}\def\Xd{4.05}\def\Xdc{5.15}\def\Xe{6.75}\def\R{8.45}
  \def\yS{2.45}\def\yT{1.65}\def\yC{0.85}\def\yA{0.3}
  \node[anchor=east, font=\scriptsize\bfseries] at (\L-0.05,\yS) {Scenario};
  \node[anchor=east, font=\scriptsize\bfseries] at (\L-0.05,\yT) {Test};
  \node[anchor=east, font=\scriptsize\bfseries] at (\L-0.05,\yC) {Code};
  \draw[pdlight, line width=0.6pt] (\L,\yT) -- (\R,\yT);
  \draw[pdlight, line width=0.6pt] (\L,\yC) -- (\R,\yC);
  \draw[pdgrey, dashed, line width=0.6pt] (\L,\yS) -- (\Xo,\yS);
  \node[anchor=south, text=pdgrey] at ({(\L+\Xo)/2-0.1},\yS+0.04) {pending change};
  \draw[pdblue, line width=2.6pt] (\Xo,\yS) -- (\Xe,\yS);
  \node[anchor=south west, text=pdblue] at (\Xo+0.12,\yS+0.07) {in the main specification};
  \draw[pdlblue, line width=2.6pt] (\Xe,\yS) -- (\R,\yS);
  \node[anchor=south, text=pdblue] at ({(\Xe+\R)/2+0.1},\yS+0.07) {updated};
  \fill[pdgrey] (\Xb-0.055,\yT-0.055) rectangle (\Xb+0.055,\yT+0.055);
  \draw[pdgrey, dashed, line width=0.6pt] (\Xb,\yT) -- (\Xb,\yS);
  \node[badge] at (\Xb-0.25,{(\yT+\yS)/2}) {B};
  \draw[pdblue, line width=0.9pt] (\Xo,\yC) -- (\Xo,\yS);
  \fill[pdblue] (\Xo,\yT) circle (0.065); \fill[pdblue] (\Xo,\yC) circle (0.065);
  \node[badge] at (\Xo,\yS) {A};
  \node[badge] at (\Xo+0.27,{(\yT+\yS)/2}) {C};
  \node[anchor=west, text=pdblue] at (\Xo+0.44,{(\yT+\yS)/2}) {checks};
  \node[anchor=west, text=pdblue] at (\Xo+0.04,{(\yC+\yT)/2}) {executes};
  \draw[pdorange, dashed, line width=0.8pt, -latex] (\Xd,\yT) -- (\Xd,\yS-0.06);
  \fill[pdorange] (\Xd,\yT) circle (0.07);
  \node[anchor=north, text=pdorange, align=center] at (\Xd+0.21,\yT-0.08) {test edits\\ (RQ1)};
  \draw[pdorange, dashed, line width=0.8pt, -latex] (\Xd+0.42,\yT) -- (\Xd+0.42,\yS-0.06);
  \fill[pdorange] (\Xd+0.42,\yT) circle (0.07);
  \draw[pdorange, dashed, line width=0.8pt, -latex] (\Xdc,\yC) -- (\Xdc,\yS-0.06);
  \fill[pdorange] (\Xdc,\yC) circle (0.07);
  \node[anchor=north, text=pdorange] at (\Xdc,\yC-0.08) {code change (RQ2)};
  \node[badge, fill=pdorange] at ({(\Xd+0.42+\Xdc)/2},{(\yT+\yS)/2}) {D};
  \filldraw[fill=white, draw=pdorange, line width=0.8pt] (\Xe,\yS) circle (0.085);
  \node[badge, fill=pdorange] at (\Xe,\yS-0.36) {E};
  \node[anchor=west, text=pdorange] at (\Xe+0.18,\yS-0.36) {RQ3: resolved?};
  \draw[pdgrey, -latex, line width=0.5pt] (\L,\yA) -- (\R+0.1,\yA);
  \foreach \x/\t in {\Xo/{archive, $t_0$}, \R/{cutoff}} {
    \draw[pdgrey, line width=0.5pt] (\x,\yA-0.05) -- (\x,\yA+0.05);
    \node[anchor=north] at (\x,\yA-0.05) {\t};
  }
  \node[anchor=north, text=pdgrey] at ({(\Xd+\Xe)/2},\yA-0.05) {later commits};
\end{tikzpicture}
\caption{Study design for one scenario. Letters refer to the steps in the text.}
\label{fig:pipeline}
\end{figure}

\textbf{Data.}
We start from SpecMine v1.0~\cite{specmine-zenodo}, the July 2026 snapshot of 470,795 specification files from 73,030 public GitHub repositories~\cite{specmine}, and select the repositories that use OpenSpec.
Following Kalliamvakou et al.~\cite{kalliamvakou2014perils}, we keep only repositories with at least 10 stars that are neither forks nor archived, which removes personal projects, duplicates and projects that are no longer maintained.
We cloned the 257 repositories whose main language is Python (79), Java (26) or TypeScript (152) on 3~November~2026, the \emph{cutoff}; Table~\ref{tab:overview} gives the counts at each step.

\textbf{(A, B) Scenarios and their tests.}
OpenSpec records each planned modification as a \emph{change}, whose \emph{delta} lists the requirements it adds, modifies or removes; a change that is not yet archived is \emph{pending}.
The command \texttt{openspec archive} merges the delta into the main specification (\texttt{openspec/specs/<capability>/spec.md})~\cite{openspec}; we call the commit that archives a change $t_0$.
For each scenario of an added or modified requirement, we collect the test functions (\emph{tests}) that the change's commits add or edit; a scenario and one of its tests form a \emph{scenario--test pair}.
A test can reveal a contradiction only if its expectations change, so we keep as \emph{candidate tests} those whose assertions are edited after $t_0$ while the change's requirements stay unchanged.

\textbf{Jury.}
For the following steps (C--E), we use a jury~\cite{verga2024juries,wang2025llmjudge} of three open-weight models, DeepSeek V4.1 Flash, GLM-5.3-Flash and GPT-OSS-120B, at temperature~0; a verdict holds if at least two jurors give it.

\textbf{Placebo.}
Agreement within the jury shows that the models judge alike, not that they judge correctly, and real prompts have no known correct answer.
We therefore run a \emph{placebo} analysis~\cite{athey2017state,moldon2021gamification}: we give the jury the same prompts with the scenarios replaced by scenarios of another change of the same repository, which share its vocabulary but which the test or commit was not written for.
We count any link or contradiction that the jury reports for a placebo as a false positive.

\textbf{(C) Linking tests to scenarios.}
A change usually adds several scenarios and tests without recording which test checks which scenario.
We therefore give each candidate test as of $t_0$, with the scenarios of its change, to the jury; each juror names the scenarios that an assertion of the test checks and quotes that assertion, and we discard answers whose quote is not in the test.
A pair is \emph{linked} if at least two jurors name its scenario.

\textbf{(D) Detecting test contradictions (RQ1).} To find test edits that contradict a scenario, we judge each commit that edits a linked test up to the cutoff, at most 500 tests and 500 edits per repository to limit the run time, unless the scenario's requirement has changed in the main specification since $t_0$ or a pending change is about to update it. The jury sees the scenario, the commit message and the commit's changes to the test and the code.
A pair is \emph{contradicted} if at least two jurors judge that one of these edits contradicts the scenario.

\textbf{(D) Detecting code contradictions (RQ2).}
To find code changes that contradict a scenario, we rerun its original test on later code in three steps.
First, we identify the code under test of each scenario--test pair: we run the linked test alone with line coverage at $t_0$, and the non-test lines that it executes are its code under test (``executes'' in Fig.~\ref{fig:pipeline}).
This requires a linked test that passes at $t_0$, which holds in 62 of the 80 repositories with a linked test (21 Python, 5 Java, 36 TypeScript).
Second, we rerun the original test, the test as of $t_0$, after each later commit that changes a line of its code under test while the scenario is unchanged.
To limit the run time, we rerun it after at most 30 commits per scenario, and once more at the cutoff if the scenario is still in the main specification.
Third, the jury judges each assertion failure, not crashes or setup errors. The jury sees the scenario, the failure message and the code change. A scenario is \emph{contradicted} if at least two jurors judge that a test failure contradicts it.

\textbf{(E) Tracking updates and resolution (RQ3).}
After a contradiction by a test edit (RQ1) or a code change (RQ2), a scenario is \emph{updated} at the first later commit at which its text in the main specification differs from its text at $t_0$, including its removal.
Scenarios contradicted shortly before the cutoff are observed only briefly, so we estimate the share updated over time with the Kaplan--Meier method~\cite{kaplan1958}, which counts each scenario only while we observe it.
A rewritten scenario \emph{resolves} an RQ1 contradiction if the jury judges that its text states what the edited test checks.

\textbf{Validation.}
To estimate how often a reported contradiction is real, we validate the verdicts of the jury manually~\cite{baltes2027llmguidelines}.
The first author labels a random sample of 98 of the contradictions reported for RQ1 (43\%) and 45 of those reported at the cutoff for RQ2 (59\%).
For each RQ, this number of cases corresponds to a margin of error of at most $\pm$10\% at a 95\% confidence level~\cite{cochran1977}.
Because the share of labeled cases differs between Python and TypeScript, we weight the confirmed share by the number of contradictions per language.
A second rater independently labels 41 of these 143 cases (29\%), and we measure the agreement with Cohen's~$\kappa$~\cite{cohen1960}.
\begin{table}[t]\centering
\caption{Dataset per language at steps (A)--(D) of Fig.~\ref{fig:pipeline}}
\label{tab:overview}\footnotesize\setlength{\tabcolsep}{3pt}
\begin{tabular}{@{}clrrr@{}}\toprule
 & & Python & Java & TypeScript \\ \midrule
  & Repositories & 79 & 26 & 152 \\
A & Scenarios in the archived changes & 33,144 & 2,602 & 82,969 \\
B & Candidate tests & 4,869 & 315 & 4,443 \\
C & Tests linked to a scenario & 1,157 & 123 & 1,181 \\
D & Pairs judged for RQ1 & 748 & 66 & 1,510 \\
 & Scenarios followed for  RQ2, by commit & 366 & -- & 726 \\
 & Scenarios followed for RQ2, at cutoff & 441 & -- & 540 \\
 \bottomrule
\end{tabular}\end{table}
\section{Results}
\label{sec:results}
\begin{table}[t]
\centering
\setlength{\tabcolsep}{3pt}
\caption{Results for RQ1--RQ3 and the manual check.}
\label{tab:results}
\begin{tabular*}{\columnwidth}{@{\extracolsep{\fill}}lrrr@{}}\toprule
 & Python & TypeScript & Total \\ \midrule
\multicolumn{4}{@{}l}{\emph{RQ1: Contradicted by test edits}} \\
Contradicted pairs & 73/748 (9.8\%) & 155/1,510 (10.3\%) & 10.1\% \\
\quad placebo & 0/733 (0\%) & 5/1,456 (0.3\%) & 0.2\% \\
Repositories affected & 13/28 & 24/46 & 37/74 \\ \midrule
\multicolumn{4}{@{}l}{\emph{RQ2: Contradicted by code changes}} \\
Contradicted scenarios & 18/366 (4.9\%) & 29/726 (4.0\%) & 4.3\% \\
Contradicted at cutoff & 29/441 (6.6\%) & 47/540 (8.7\%) & 7.7\% \\ \midrule
\multicolumn{4}{@{}l}{\emph{RQ3: Updates of contradicted scenarios}} \\
Unchanged, RQ1 pairs & 53/69 (76.8\%) & 95/143 (66.4\%) & 69.8\% \\
Unchanged, RQ2 scenarios & 18/18 (100\%) & 22/29 (75.9\%) & 85.1\% \\
Rewritten to match test & 4/69 (5.8\%) & 16/143 (11.2\%) & 9.4\% \\ \midrule
\multicolumn{4}{@{}l}{\emph{Manual check}} \\
RQ1 confirmed & 38/62 (61\%) & 22/36 (61\%) & 61\% \\
RQ2 confirmed & 15/22 (68\%) & 10/23 (43\%) & 53\% \\
Agreement ($\kappa$) & & & 0.61 \\ \bottomrule
\end{tabular*}
\end{table}
\subsection*{RQ1: Contradictions by test edits}
\textbf{Later test edits contradict 10\% of the pairs:}
The jury reports a contradiction in 9.8\% of the 748 Python pairs, 10.3\% of the 1,510 TypeScript pairs, and none of the 66 Java pairs (Table~\ref{tab:results}).
For the placebo pairs, it reports 0\% in Python and 0.3\% in TypeScript.
Because Java has no contradicted pairs, we report the remaining results only for Python and TypeScript.
In the manual check, we confirm 60 of the 98 labeled contradictions (61\% $\pm$ 10\%, weighted by language). We also label 20 pairs that the jury reported as consistent and find no contradiction among them.
In 177 of the 228 contradicted pairs (77.6\%), the contradiction already appears at the first test edit after $t_0$.

\textbf{Most contradictions concern behavior:}
In 62\% of the contradicted pairs, the edited test expects a different behavior than the scenario describes.
In another 33\%, only a name differs, because the scenario still uses an identifier, file path or label that the test no longer uses. For the remaining 5\%, the jurors disagree on the kind of contradiction.
\subsection*{RQ2: Contradictions by code changes}
\textbf{At the cutoff, the code contradicts 7.7\% of the scenarios:}
At the cutoff, we could still run the original test of 981 scenarios.
For 76 of them (7.7\%), the test fails and the jury judges that the code contradicts the scenario (Table~\ref{tab:results}).
In the manual check, we confirm 25 of the 45 labeled contradictions at the cutoff (53\% $\pm$ 10\%, weighted by language).
Such contradictions also appear when we follow the code commit by commit: later changes contradict 47 of 1,092 scenarios (4.3\%).
The placebo yields only one contradiction in each analysis.

\textbf{Most contradicting code changes also edit the test:}
For 45 of these 47 scenarios, the commit that changes the code also edits the test, but not the scenario.
The test and the code thus stay consistent, while the specification falls behind.
RQ2 therefore largely observes the same commits as RQ1, but from the side of the code.
\subsection*{RQ3: Updates of contradicted scenarios}

\textbf{Most contradictions persist:}
Four months after the contradicting test edit, 75\% of the contradicted scenarios in Python and 68\% in TypeScript have still not been updated (Fig.~\ref{fig:fate}).
Of the scenarios that are updated, half are updated within 12 days in Python and within 26 days in TypeScript.

\textbf{Updates delete the scenario more often than they rewrite it:}
We follow 212 of the 228 contradicted pairs, because the scenarios of the other 16 were not merged as written in the delta.
Of these 212 pairs, 148 (69.8\%) remain unchanged until the cutoff, while in the other 64, the scenario is updated: it is deleted in 36 and rewritten in 28.
Without the 34 pairs rejected in our manual check, 122 of the remaining 178 (68.5\%) are unchanged.
A deletion removes the contradiction, but also the description of the behavior.
Some commits update the specification to make it consistent with the implementation, as in the commit ``sync specs with code and fix drift-audit bugs (spec drift round 2)''~\cite{dialchat_sync} and ``docs(openspec): archive implemented changes and bring main specs in line with the code''~\cite{tsukuyomi_sync}.

\textbf{Editing the specification does not always resolve the contradiction.}
For 60.4\% of the unchanged pairs in Python and at least 40.0\% in TypeScript, a later OpenSpec change edits the specification, but not the contradicted scenario.
The same happens when commits edit the specification directly.
In one repository, a commit removes the ID column from a grid and updates the test~\cite{dialadmin_grid}.
Two later commits edit the specification~\cite{dialadmin_history}, but at the cutoff it still requires the grid to ``show columns for name, id, description, and version''~\cite{dialadmin_spec}.
\definecolor{kmblue}{HTML}{1F5F8B}
\definecolor{kmorange}{HTML}{C8501E}
\definecolor{kmgrid}{HTML}{E3E7EB}
\begin{figure}[t]
\centering
\begin{tikzpicture}
\begin{axis}[width=0.84\columnwidth, height=4cm,
  xmin=0, xmax=120, ymin=0, ymax=45,
  xtick={0,30,60,90,120}, ytick={0,10,20,30,40},
  xlabel={Days since the contradicting commit},
  ylabel={Scenarios updated (\%)},
  font=\scriptsize, axis lines*=left, tick align=outside,
  ymajorgrids, grid style={kmgrid},
  every axis plot/.append style={const plot, line width=1pt},
  clip=false]
\addplot[kmblue] coordinates {(0.0,0.0) (0.0,4.3) (0.1,5.8) (5.7,7.2) (9.0,8.7) (10.6,10.1) (10.9,11.6) (13.0,13.0) (19.8,14.5) (58.8,16.0) (95.9,23.1) (102.8,25.2) (120.0,25.2)};
\addplot[kmorange] coordinates {(0.0,0.0) (0.0,0.7) (0.3,2.1) (0.9,2.8) (1.8,3.5) (6.2,4.2) (6.9,5.6) (7.1,6.3) (9.1,7.1) (10.3,8.5) (11.0,9.2) (11.1,10.7) (11.4,11.4) (14.0,13.5) (14.8,14.3) (15.9,15.0) (19.3,15.7) (19.7,16.4) (26.0,20.2) (27.4,23.1) (35.2,23.9) (35.8,24.7) (45.1,25.6) (46.7,26.4) (55.6,27.3) (69.2,28.2) (71.6,29.1) (74.6,30.0) (95.8,32.1) (120.0,32.1)};
\node[anchor=west, text=kmblue, inner sep=1pt] at (axis cs:121,25.2) {Python};
\node[anchor=west, text=kmorange!85!black, inner sep=1pt] at (axis cs:121,32.1) {TypeScript};
\end{axis}
\end{tikzpicture}
\caption{Share of scenarios updated after a contradicting test edit (Kaplan--Meier estimate).}
\label{fig:fate}
\end{figure}
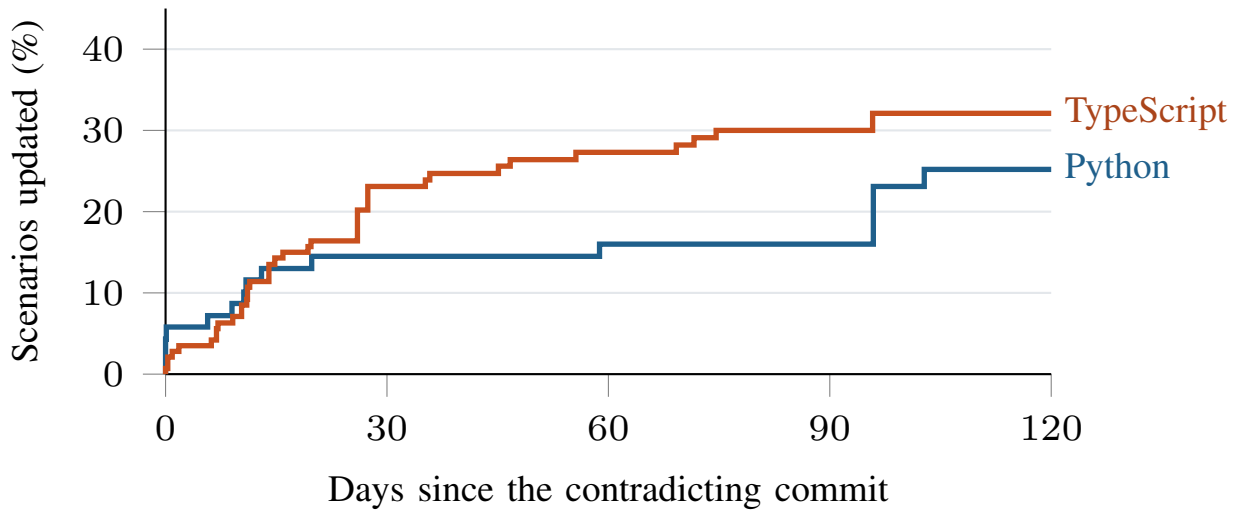

\section{Threats to Validity}
\label{sec:threats}
The jury can produce false positives by linking a test to the wrong scenario or by judging a test edit as a contradiction although the expected behavior is unchanged.
It can also miss contradictions, although we found none among 20 pairs that it reported as consistent.
In RQ2, we consider a code change only if a linked test fails, so we miss contradictions that no linked test detects.
Moreover, we follow only tests whose assertions are later edited.
This selection may explain why the contradictions in RQ2 co-occur with test edits, and the RQ2 rates may not hold for scenarios whose tests are never edited.
Additionally, we study only open-source OpenSpec repositories, so the results may not hold for other SDD tools or industrial projects.

\section{Ethical Implications}
We analyze only public repositories, do not contact their developers, and do not evaluate individual developers or projects.
The commits that we cite serve only as examples.
A contradiction does not show that a developer made a mistake, because we do not determine whether the specification or the code is correct.

\section{Conclusion}
\label{sec:conclusion}
Based on our results, we make the following suggestions:

\noindent
\textbf{(C1) SDD tool builders} should keep a link from each scenario to the tests that check it.
When a later change edits an assertion in one of these tests, the tool can then ask whether the scenario must be updated as well.

\noindent
\textbf{(C2) Developers using SDD} should update or remove a scenario in the same commit whose test edit or code change contradicts it.
Most contradicted scenarios remain unchanged after four months (RQ3), so the commit that makes the edit is the natural place for the update.

\noindent
\textbf{(C3) Researchers} should study whether contradicted scenarios are followed by more bug fixes, as inconsistent updates of code comments are~\cite{ibrahim2012}.
A further question is whether the share of contradicted scenarios differs in tools that record modifications differently from OpenSpec, such as Spec Kit and Kiro.

\section{Data Availability}
The data underlying this article are available from the authors upon reasonable request.

\bibliographystyle{IEEEtran}
\bibliography{references}

\end{document}